%% file: main.tex
\documentclass[journal,10pt]{IEEEtran}

\usepackage[T1]{fontenc}
\usepackage{amsmath,amssymb,mathtools}
\usepackage{booktabs,multirow,array}
\usepackage{graphicx}
\usepackage[caption=false,font=footnotesize]{subfig}
\usepackage{algorithm}
\usepackage{algpseudocode}
\usepackage{url}
\usepackage{xcolor}
\usepackage{tikz}
\usetikzlibrary{arrows.meta,positioning,fit,backgrounds}
\usepackage{pgfplots}
\usepackage{pgfplotstable}
\pgfplotsset{compat=1.18}

\definecolor{certred}{HTML}{E45756}
\definecolor{certblue}{HTML}{4C78A8}
\definecolor{certgreen}{HTML}{54A24B}
\input{generated/macros}

\title{Correctness-Certified Anytime Spatial Joins---Benefits, Limits, and Cache Reuse}

\author{Shayma Alkobaisi and Anas Ali%
\thanks{S. Alkobaisi is with the Department of Computer Science and Software Engineering, United Arab Emirates University, Al Ain, United Arab Emirates.}%
\thanks{Anas Ali is with the Department of Computer Science, National University of Modern languages, Lahore, Pakistan.}}

\begin{document}
\maketitle

\begin{abstract}
Interactive geographic analyses need usable spatial-join answers before exact polygon refinement finishes. This paper studies CERTIJOIN, an interruption-safe execution protocol that maintains deterministic lower and upper bounds on the number of intersecting candidate pairs. Each pair follows a conservative oriented-bounding-box, convex-hull, and exact-geometry ladder. A learned scheduler, trained with leave-one-county-out supervision, may reorder or skip refinement actions, but it never predicts truth; only sound certificates or the exact GEOS predicate change the bounds. Exact decisions are cached across related pan, zoom, or filter queries. We evaluate five seeded samples from each of three 2025 United States Census TIGER/Line AREAWATER county datasets under four displacement regimes, yielding 60 workloads and 24,109 candidate pairs. Every recorded interval contains the exact answer, with zero certificate violations. The result is deliberately negative: CERTIJOIN reaches 10 percent relative bound width in 23.57 milliseconds on average, versus 15.50 milliseconds for a vertex-count-ordered exact baseline, and its normalized bound area is worse. An unattainable oracle reaches 13.11 milliseconds, showing headroom but not a deployable advantage. In contrast, reusing exact pair decisions across overlapping queries provides a 1.68-fold speedup. These findings delineate when certified refinement helps and establish guardrails for future schedulers.
\end{abstract}


\input{sections/introduction}
\input{sections/related_work}
\input{sections/problem}
\input{sections/method}
\input{sections/evaluation}
\input{sections/results}
\input{sections/discussion}
\input{sections/artifact}
\input{sections/conclusion}

\IEEEtriggeratref{27}
\bibliographystyle{IEEEtran}
\bibliography{references}

\end{document}

%% file: generated/macros.tex
\newcommand{\NumWorkloads}{60}
\newcommand{\NumSeeds}{5}
\newcommand{\NumCandidates}{24,109}
\newcommand{\CertTimeTen}{23.57}
\newcommand{\ExactComplexTimeTen}{15.50}
\newcommand{\CacheSpeedup}{1.68}
\newcommand{\CacheSpeedupCI}{[1.57,~1.79]}
\newcommand{\CacheHitFraction}{0.569}
\newcommand{\CertViolations}{0}
\newcommand{\RepresentativeWorkload}{Miami\_Dade\_FL\_s1103\_d0.10}

%% file: sections/introduction.tex
\section{Introduction}
Polygon intersection joins sit behind map overlays, environmental screening, infrastructure planning, and exploratory geographic information systems. Their familiar filter--refine structure hides an interaction problem: a user may pan, zoom, change a filter, or abandon a query before every candidate polygon pair has reached exact refinement. Conventional engines optimize completed-query throughput. If interrupted, however, a partially executed join generally exposes neither a complete answer nor a deterministic statement about how far the partial answer may be from completion.

Approximate query processing attacks latency by sampling and reporting probabilistic error. That trade is unsuitable when downstream decisions require an exact predicate and an auditable bound. Progressive geospatial interlinking instead prioritizes promising pairs, but an early prefix need not bound the final count \cite{papadakis2022progressive,a5}. Recent learned spatial optimizers choose algorithms, partitions, and parameters before or around a join \cite{vu2021optimizer,vu2024sjml,zhang2024learning,migliorini2024embeddings}. Recent raster-interval filters can soundly reject or accept some polygon pairs before full refinement \cite{georgiadis2023intervals,georgiadis2025raster,a6,a8,a12}. None of these results, by itself, answers the interruption question: \emph{after an arbitrary amount of work, what deterministic interval must contain the exact join count?}

\begin{figure*}[t]
  \centering
  \includegraphics[width=\textwidth]{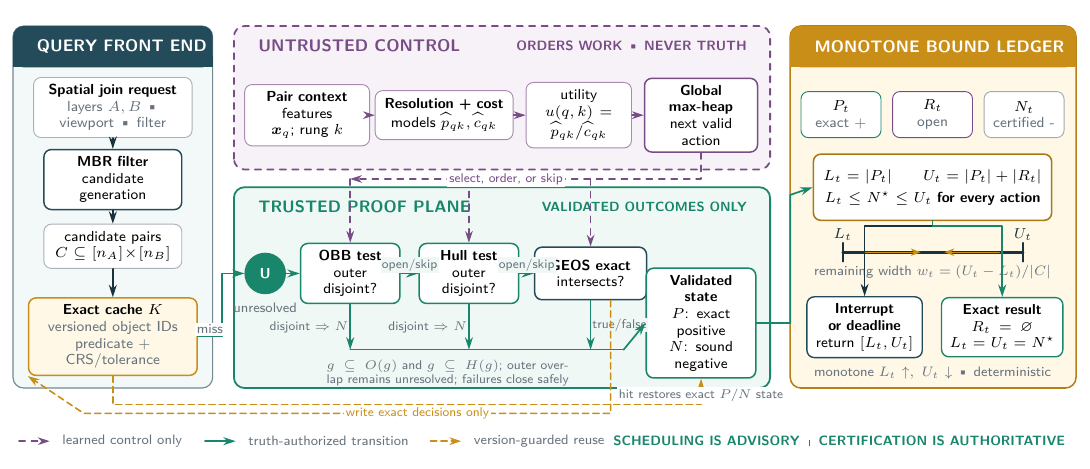}
  \caption{System architecture. Candidate pairs first consult a
  version-guarded exact-result cache. Cache misses enter a trusted conservative
  OBB--hull--exact action plane, while an explicitly untrusted learned controller
  may only order or skip valid actions. Only outer-disjoint certificates or the
  exact predicate change pair state. A monotone ledger emits the deterministic
  interval $[L_t,U_t]$ after every action and converges to $N^\star$ when no
  unresolved pairs remain. Dashed plum arrows denote advisory scheduling,
  solid green arrows denote truth-authorized transitions, and dashed gold
  arrows denote version-guarded reuse.}
  \label{fig:architecture}
\end{figure*}

We study CERTIJOIN, the architecture in Fig.~\ref{fig:architecture}. It separates truth from scheduling. Conservative outer geometries and the exact predicate are the only authorities permitted to update pair state. A learned model predicts resolution-per-cost solely to order work; a bad model can waste time but cannot corrupt the answer. An aggregate ledger maps resolved and unresolved pairs to a lower and upper count after every action. A session cache reuses exact pair decisions when related map queries overlap.

The central empirical result is not the hoped-for speedup. On \NumWorkloads{} real-data workloads, a simple exact baseline that processes low-vertex pairs first reaches a 10\% normalized bound width in \ExactComplexTimeTen{}~ms on average, whereas CERTIJOIN requires \CertTimeTen{}~ms. Learned scoring overhead and weak cross-county cost transfer dominate the few extra negative certificates. An oracle ordering is faster than both, so scheduling headroom exists, but oracle performance is not deployable evidence. Cache reuse is positive: with 70\%-overlapping query pair sets, the second query obtains a \CacheSpeedup{}$\times$ mean speedup, with bootstrap interval \CacheSpeedupCI{}. Reporting both sides is essential; omitting the strong exact baseline would reverse the paper's practical conclusion.

We ask three research questions. \textbf{RQ1:} Does the protocol preserve deterministic bounds and exact completion at every interruption? \textbf{RQ2:} Does learned certificate scheduling improve time-to-usable-bound over strong exact and certificate baselines? \textbf{RQ3:} Can related-query reuse compensate for certificate and scheduling overhead?

The contributions are:

\begin{itemize}
\item An interruption-safe spatial-join count protocol whose invariant is independent of the learned scheduler, together with a selective OBB--hull--exact action ladder and exact-result session cache.
\item A reproducible, leave-one-county-out evaluation over \NumCandidates{} measured candidate-pair traces, seven policies, four displacement regimes, and \NumSeeds{} seeds, with paired tests, corrected confidence intervals, effect sizes, and all failed pilots retained.
\item A negative systems finding and break-even analysis: the implemented learner does not beat vertex-count exact ordering for isolated queries, while cross-query reuse does help; the released evidence identifies the resolution probability and overhead conditions required for future success.
\end{itemize}

This paper deliberately narrows its novelty in light of a July 2026 preprint that already provides progressive, provably exact joins over compressed geometry \cite{mandarapu2026decode,a9,a10,a11}. We do not claim to originate multiresolution certification. Our focus is interruption-time aggregate bounds, scheduling failure modes, and reusable interactive-session state.

%% file: sections/related_work.tex
\section{Related Work and Novelty Boundary}

\subsection{Spatial join execution}

The classical multi-step design uses inexpensive geometry approximations to filter candidates before exact refinement \cite{brinkhoff1994multistep}. The survey by Jacox and Samet organizes spatial-join techniques around indexing, partitioning, plane sweeps, and cost tradeoffs \cite{jacox2007techniques}. Large-data systems subsequently moved these principles into MapReduce and Spark: Hadoop-GIS \cite{aji2013hadoopgis}, SpatialHadoop \cite{eldawy2015spatialhadoop}, GeoSpark \cite{yu2015geospark}, and Simba \cite{xie2016simba}. Comparative evaluation shows that system and workload choices materially affect outcomes \cite{pandey2018systems}. SPINOJA addresses skew in parallel in-memory joins \cite{nobari2014spinoja}; SJMR and later adaptive replication address distributed partition execution \cite{zhang2009sjmr,koutroumanis2025adaptive}. GPU work accelerates spatial algebra and complete query engines \cite{doraiswamy2020gpu,doraiswamy2022spade}. The 2025 large-geometry study continues to optimize complete exact joins \cite{bast2025joins}. These systems establish important throughput baselines, but they do not maintain a count interval after every pair action.

Beast broadens the distributed system layer with extensible spatial operators and storage choices \cite{eldawy2021beast}, but it likewise targets complete query execution rather than interruption-time bounds.

\subsection{Geometry approximations and compact representations}

Raster Intervals insert a strong intermediate filter between MBRs and exact geometry \cite{georgiadis2023intervals}; the journal extension formalizes raster-interval object approximations and reports sound true/false filtering \cite{georgiadis2025raster}. Compact-grid representations also accelerate distance joins \cite{braghetto2024distance}. CERTIJOIN's oriented bounding boxes (OBBs) and convex hulls are simpler conservative supersets and are not presented as better filters. They were chosen so the prototype's certificate argument is transparent: disjoint supersets imply disjoint originals. A 2026 preprint goes substantially further, using Douglas--Peucker levels and Hausdorff margins to certify exact joins while reducing decode work \cite{mandarapu2026decode}. That work precludes any novelty claim for progressive exact geometry certification. Its objective is bytes decoded per pair; ours is the aggregate interval available at a deadline and the scheduling/caching system around that invariant.

\subsection{Learned spatial optimization}

LISA demonstrates learned spatial indexing \cite{qi2020lisa}; SLBRIN and STUBRIN extend the design space to block-range and spatiotemporal settings \cite{slbrin2023,stutbrin2026}. WISK makes an index workload-aware \cite{sheng2023wisk}. At query-planning level, the learned spatial-join optimizer and its SJML journal extension predict selectivity, costs, partitioning, partition count, and sweep direction \cite{vu2021optimizer,vu2024sjml}. A generic spatial-embedding model seeks portability across unseen datasets \cite{migliorini2024embeddings}, while recent tutorial work records generalization and integration as open problems \cite{zhang2024learning}. PolyCard learns cardinalities for polygon-intersection queries \cite{polycard2025}. SOLAR reuses learned partitioners across similar distributed workloads \cite{liu2025solar}. CERTIJOIN borrows the principle that learning should advise an exact engine, but moves the decision unit from a plan to a pair action. Its held-out-county failure provides direct evidence for the generalization/overhead concern.

\subsection{Progressive and interactive analytics}

Progressive visual analytics argues that in-progress computation should support user reasoning rather than freeze an interface until completion \cite{stolper2014progressive}. Static and dynamic progressive geospatial interlinking orders candidate comparisons so likely links appear early \cite{papadakis2022progressive}. Such prefixes optimize discovery but are not deterministic bounds: undiscovered positives may remain anywhere in the unresolved suffix. CERTIJOIN's lower bound counts only exact positives; its upper bound adds every unresolved candidate. Thus it sacrifices optimism for an auditable envelope.

\subsection{Novelty statement}

The audited novelty is narrow. First, the bound ledger turns sound pair states into an interruption certificate for a join count. Second, an explicitly untrusted learner selects among the next conservative action and exact refinement without changing truth. Third, exact pair states persist across related queries. The artifact's literature matrix records these dimensions for the 15 closest works. The evaluation does not establish a faster isolated query, so the contribution is a correctness construction plus an empirical boundary, not a state-of-the-art runtime claim.

%% file: sections/problem.tex
\section{Problem Formulation}

Let $A=\{a_i\}_{i=1}^{n_A}$ and $B=\{b_j\}_{j=1}^{n_B}$ be polygon or multipolygon collections. After an MBR filter, let $C\subseteq [n_A]\times[n_B]$ be the candidate set. The exact intersection join and its count are
\begin{align}
J(A,B) &= \{(i,j)\in C: a_i\cap b_j\neq\emptyset\}, \label{eq:join}\\
N^\star &= |J(A,B)|=\sum_{q\in C} y_q,\quad y_q\in\{0,1\}. \label{eq:count}
\end{align}
The interactive task is not merely to return $N^\star$ eventually. At any interruption time $t$, the engine must return $[L_t,U_t]$ satisfying
\begin{equation}
L_t\le N^\star\le U_t. \label{eq:invariant}
\end{equation}
This guarantee must hold for every dataset and scheduler prediction, not with a confidence level.

For candidate $q$, define state $s_q(t)\in\{\mathsf{P},\mathsf{N},\mathsf{U}\}$ for certified positive, certified negative, or unresolved. In this implementation, positive state is assigned only by exact intersection; negative state can follow a sound outer-disjoint certificate or an exact predicate. Let
\begin{align}
P_t &= \{q:s_q(t)=\mathsf{P}\},\qquad
R_t = \{q:s_q(t)=\mathsf{U}\}, \label{eq:sets}\\
L_t &= |P_t|,\qquad U_t=|P_t|+|R_t|. \label{eq:bounds}
\end{align}
Every unresolved pair may still be positive, which makes $U_t$ conservative. Every member of $P_t$ has been exactly verified, which makes $L_t$ conservative. Equation~\eqref{eq:invariant} follows immediately.

We normalize the remaining uncertainty by the candidate count,
\begin{equation}
w_t=\frac{U_t-L_t}{\max(1,|C|)}, \label{eq:width}
\end{equation}
and measure time to a usable tolerance $\epsilon$ as
\begin{equation}
T_\epsilon=\inf\{t\ge0:w_t\le\epsilon\}. \label{eq:tolerance}
\end{equation}
The primary tolerance is $\epsilon=0.10$; 0.50, 0.25, 0.05, and exact completion are recorded as secondary points. A global anytime score integrates the width over normalized query time $\tau=t/T_0$:
\begin{equation}
\mathrm{AUC}=\int_0^1 w_{\tau T_0}\,d\tau, \label{eq:auc}
\end{equation}
where $T_0$ is exact-completion time for the same policy. Lower values are better. Normalization compares curve shape; $T_\epsilon$ and $T_0$ preserve absolute overhead.

The scheduler observes inexpensive pair features $x_q$ and the current ladder position. It may select any valid next action, including skipping directly to exact refinement. It is forbidden to set $y_q$ from a prediction. We seek small $T_\epsilon$ subject to Eq.~\eqref{eq:invariant}, exact completion, and practical scheduling overhead.

%% file: sections/method.tex
\section{CERTIJOIN}

\subsection{Conservative pair ladder}

For geometry $g$, preprocessing constructs its minimum rotated rectangle $O(g)$ and convex hull $H(g)$. Numerical containment is checked with GEOS; if floating-point boundary effects make \texttt{covers} false, the approximation is expanded by a scale-relative epsilon until it covers $g$ or preprocessing fails closed. Hence
\begin{equation}
g\subseteq O(g),\qquad g\subseteq H(g). \label{eq:superset}
\end{equation}
For pair $(a,b)$ and outer operator $Q\in\{O,H\}$,
\begin{equation}
Q(a)\cap Q(b)=\emptyset\ \Longrightarrow\ a\cap b=\emptyset. \label{eq:negative-cert}
\end{equation}
This is the only non-exact certificate used. A positive overlap of outer geometries is unresolved, not positive. The final GEOS predicate determines the exact label.

The two approximations need not be nested with one another. Soundness requires only that each independently cover its source. The word ``ladder'' denotes action order, not set inclusion. This distinction avoids an invalid monotonicity assumption and permits the scheduler to skip an action.

\subsection{Stage-specific learned scheduling}

Each candidate exposes MBR intersection-over-union, area ratio, normalized centroid gap, log vertex counts, perimeter, MBR fill, compactness, and two interaction terms. On the two training counties, stage $k$ fits a logistic resolution model and a ridge log-cost model:
\begin{align}
\widehat p_{qk} &= \sigma(\beta_k^\top x_q+b_k), \label{eq:prob}\\
\widehat c_{qk} &= \exp(\gamma_k^\top x_q+d_k)-1. \label{eq:cost}
\end{align}
Standardization is folded algebraically into the coefficients after fitting, so online inference is a matrix product. The predicted information-per-cost score is
\begin{equation}
u(q,k)=\frac{\widehat p_{qk}}{\max(\widehat c_{qk},0.1\ \mu\mathrm{s})}. \label{eq:utility}
\end{equation}
For an exact action, $\widehat p=1$. If exact utility exceeds the next certificate utility, the scheduler skips to exact. A max-heap selects the action with largest $u$ globally. This greedy rule approximates early width reduction because every resolved pair decreases $U-L$ by one.

\begin{algorithm}[t]
\caption{Certified anytime join scheduling}
\label{alg:schedule}
\begin{algorithmic}[1]
\Require Candidate traces/actions $C$, optional exact cache $K$
\State $P\gets\emptyset$, $R\gets C$
\ForAll{$q\in C$ with a valid key in $K$}
  \State move $q$ from $R$ to $P$ if $K[q]=1$, else remove $q$ from $R$
\EndFor
\State score each valid next action; initialize max-heap $Q$
\While{$R\neq\emptyset$}
  \State $(q,k)\gets\Call{PopMax}{Q}$; execute action $k$
  \If{action soundly resolves $q$}
    \State remove $q$ from $R$; add to $P$ iff positive; update $K$
  \Else
    \State choose and enqueue the next certificate or exact action
  \EndIf
  \State \textbf{emit} $(|P|,|P|+|R|)$
\EndWhile
\end{algorithmic}
\end{algorithm}

\subsection{Why learning cannot break correctness}

The scheduler controls only which validated action runs next. Initially, $P_0=\emptyset$ and $R_0=C$, so $0\le N^\star\le|C|$. An exact positive moves one true positive from $R$ to $P$; an exact negative or Eq.~\eqref{eq:negative-cert} removes one true negative from $R$. No other transition is allowed. Induction over actions proves Eq.~\eqref{eq:invariant} for every emitted state. When $R=\emptyset$, $L=U=N^\star$. The proof is agnostic to feature error, distribution shift, action order, interruption time, and cache hit rate.

\subsection{Session cache}

An exact result for stable object versions can be reused under a changed viewport or non-geometric filter. Let a cache key be
\begin{equation}
\kappa(q)=(\mathrm{id}(a),\mathrm{ver}(a),\mathrm{id}(b),\mathrm{ver}(b),\pi), \label{eq:cachekey}
\end{equation}
where $\pi$ identifies the predicate and numerical policy. Reuse is valid only if all key components match. The prototype's immutable benchmark uses object-index pairs, which is equivalent within one translated session. Algorithm~\ref{alg:cache} describes the conservative rule.

\begin{algorithm}[t]
\caption{Exact-result reuse for a related query}
\label{alg:cache}
\begin{algorithmic}[1]
\Require New candidates $C'$, versioned exact cache $K$
\ForAll{$q\in C'$}
  \If{$\kappa(q)\in K$}
    \State resolve $q$ from $K[\kappa(q)]$ at zero predicate cost
  \Else
    \State leave $q$ unresolved for Algorithm~\ref{alg:schedule}
  \EndIf
\EndFor
\State invalidate entries whenever geometry, predicate, CRS, or tolerance changes
\end{algorithmic}
\end{algorithm}

For cold second-query time $T_c$ and warm time $T_w$, reported cache acceleration is
\begin{equation}
S_{\mathrm{cache}}=T_c/T_w. \label{eq:cache-speedup}
\end{equation}
Preprocessing and cache population are not hidden: the artifact records first-query, cold-second, warm-second, hit count, and pair count separately.

%% file: sections/evaluation.tex
\section{Experimental Methodology}

\subsection{Datasets and workload construction}

We use official 2025 U.S. Census TIGER/Line AREAWATER polygon files for Maricopa County, Arizona; Miami-Dade County, Florida; and Harris County, Texas. Table~\ref{tab:data} reports full-file morphology. These counties provide distinct sample sizes and extremes, but they are not claimed to represent all polygon data.

\begin{table}[t]
\caption{Source dataset morphology before sampling.}
\label{tab:data}
\centering
\resizebox{\columnwidth}{!}{\input{generated/tables/datasets}}
\end{table}

For each county and seed, we sort by vertex count, sample proportionally from six equal-frequency strata, then apply a seeded shuffle. This final shuffle is crucial: an earlier pilot returned strata in increasing complexity, accidentally giving FIFO a cheap-first order. The affected run is retained in the audit directory. Each definitive sample contains 420 polygons. We translate a copy by 0.10, 0.25, 0.50, or 1.00 times the sample's median MBR diagonal (vertical displacement is 0.61 times the horizontal displacement), then enumerate MBR candidates with a Shapely STRtree. Five seeds yield $3\times4\times5=\NumWorkloads{}$ workloads and \NumCandidates{} candidate traces.

Invalid source polygons are repaired with GEOS \texttt{buffer(0)}; empty and non-polygonal results are excluded. Coordinates remain in the source geographic CRS. Timings cover refinement actions and measured scheduling operations, while object-ladder construction is treated as reusable preprocessing. The experiment is therefore a refinement microbenchmark rather than an end-to-end distributed-engine comparison.

\subsection{Policies}

We compare seven policies. \emph{Exact FIFO} runs exact predicates in seeded candidate order. \emph{Exact Vtx} is a strong transparent baseline that processes ascending summed vertex count. \emph{Exact ML} orders exact actions by the same learned cost model used by CERTIJOIN, isolating certificate value. \emph{Cert FIFO} forces OBB, hull, then exact actions in FIFO order. \emph{Cert Vtx} uses a deterministic overlap/complexity priority. \emph{CERTIJOIN} selectively skips or schedules certificate actions with Eq.~\eqref{eq:utility}. \emph{Oracle} orders using measured resolution divided by measured cost and is an unattainable ceiling, never a deployable baseline.

The 2023/2025 raster-interval and 2026 compressed-geometry methods are the most relevant recent algorithms \cite{georgiadis2023intervals,georgiadis2025raster,mandarapu2026decode}. Their public implementations operate on different representations and account for different work (raster intervals or decoded bytes), so labeling our OBB/hull prototype as either method would be misleading. We therefore compare them conceptually and record the absence of a controlled executable comparison as a submission limitation. Likewise, PostGIS and Sedona measure full system behavior, whereas the present traces isolate candidate refinement. A production-engine claim requires those baselines and is outside the evidence reported here.

\subsection{Training protocol and metrics}

For each test county and seed, the model trains on all four regimes from the other two counties using the matching seed; no action label from the held-out county is used. Stage-specific logistic regression predicts certificate resolution, and ridge regression predicts log cost. Standardization is compiled into coefficients before online scoring. Hyperparameters were fixed after disclosed engineering pilots rather than selected on test-fold performance.

The primary metric is $T_{0.10}$. Secondary metrics are $T_{0.50}$, $T_{0.25}$, $T_{0.05}$, exact completion $T_0$, normalized AUC, action count, certificate resolution, cache speedup, and cache-hit fraction. We validate every emitted interval, monotonicity, and exact final equality. For each primary comparison we use a paired two-sided Wilcoxon signed-rank test across 60 workload identities, a paired rank-biserial effect $r_{rb}$, a 5,000-resample bootstrap interval for the mean paired difference, and Holm correction across the reported comparisons. Positive $T_{0.10}$ differences mean CERTIJOIN is slower.

\subsection{Hardware and reproducibility}

The frozen run used Windows 10 build 19045, Python 3.12.14, an Intel Family 6 Model 142 processor with two physical/four logical CPUs, and 8.46~GB RAM. Shapely 2.1.2 supplies GEOS predicates. The repository pins Python packages, records raw-data hashes, stores the environment and all traces, and provides a one-command PowerShell reproduction path. Failed boosted-model, buffered-simplification, pooled-model, and order-biased pilots are preserved rather than overwritten. All paper plots are PGFPlots/TikZ reading generated CSV files; matching Python PNG and vector-PDF figures support independent inspection.

%% file: generated/tables/datasets.tex
\begin{tabular}{lrrr}
\toprule
County & Polygons & Median vertices & Max vertices \\
\midrule
Maricopa-AZ & 1,253 & 14 & 4,086 \\
Miami-Dade-FL & 2,378 & 33 & 20,583 \\
Harris-TX & 5,889 & 17 & 5,629 \\
\bottomrule
\end{tabular}

%% file: sections/results.tex
\section{Results}

\subsection{RQ1: correctness certificates}

Across all policies and every recorded point, the validator checks $L_t\le N^\star\le U_t$, nondecreasing lower bounds, nonincreasing upper bounds, and $L_{T_0}=U_{T_0}=N^\star$. It finds \CertViolations{} cases in which an outer-disjoint certificate hides a true exact intersection. This finite test does not replace the set argument in Eq.~\eqref{eq:negative-cert}, but it checks implementation agreement on \NumCandidates{} real candidate pairs. RQ1 is supported for the evaluated code and traces.

\subsection{RQ2: isolated-query performance}

Table~\ref{tab:main} reports means over 60 workloads. Exact Vtx is the best implementable policy at the primary tolerance (\ExactComplexTimeTen{}~ms); CERTIJOIN requires \CertTimeTen{}~ms. Exact FIFO also beats CERTIJOIN. The learned certificate policy is essentially tied with Exact ML, showing that selective certificates neither repair nor materially worsen the learned ordering once both pay model-scoring overhead. Forced certificate ladders execute 2.54 actions per candidate and are substantially slower.

\begin{table}[t]
\caption{Definitive results (lower is better for all timing/AUC columns).}
\label{tab:main}
\centering
\resizebox{\columnwidth}{!}{\input{generated/tables/main_results}}
\end{table}

\begin{figure*}[t]
\centering
\subfloat[Time to 10\% width.]{\begin{minipage}{0.32\textwidth}\centering\input{figures/tikz/fig_time10}\end{minipage}\label{fig:time10}}
\hfill
\subfloat[Normalized bound AUC.]{\begin{minipage}{0.32\textwidth}\centering\input{figures/tikz/fig_auc}\end{minipage}\label{fig:auc}}
\hfill
\subfloat[Exact completion.]{\begin{minipage}{0.32\textwidth}\centering\input{figures/tikz/fig_total}\end{minipage}\label{fig:total}}
\caption{Mean results with 95\% bootstrap intervals. CERTIJOIN beats forced certificate policies, but not strong exact ordering. The oracle is a ceiling, not an implementation.}
\label{fig:overview}
\end{figure*}
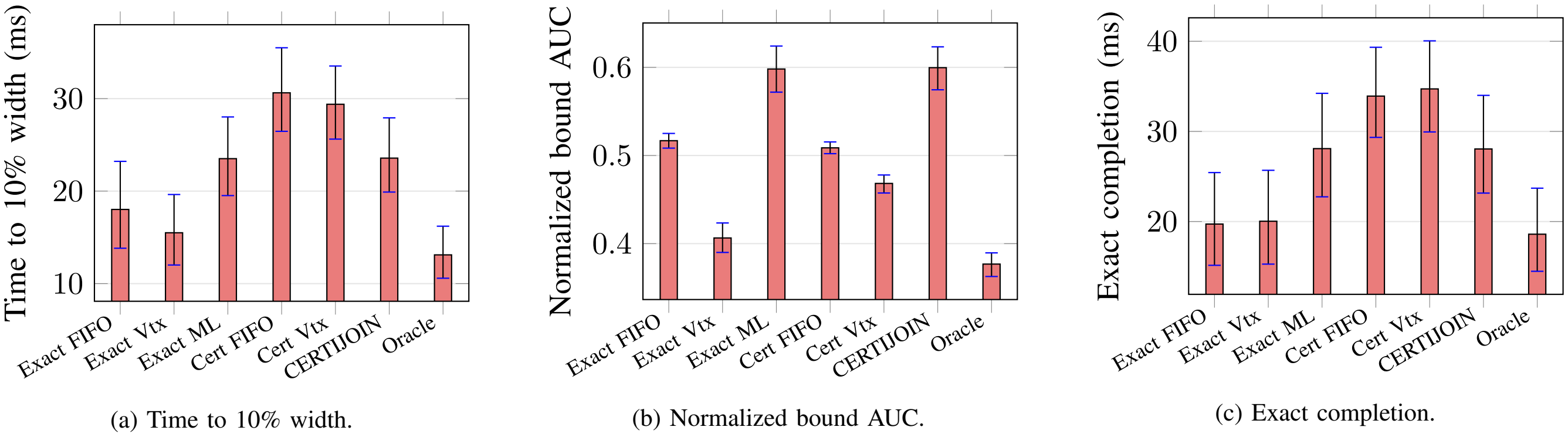

The paired differences in Table~\ref{tab:stats} make the negative result unambiguous. Relative to Exact Vtx, CERTIJOIN is 8.07~ms slower on average; the 95\% bootstrap interval is [7.12, 9.02]~ms and $r_{rb}=1.00$. Relative to Exact ML, the difference is 0.06~ms with an interval spanning zero. CERTIJOIN does beat Cert FIFO and Cert Vtx, confirming that selective skipping is necessary but insufficient.

\begin{table}[t]
\caption{Paired $T_{0.10}$ differences: CERTIJOIN minus baseline.}
\label{tab:stats}
\centering
\resizebox{\columnwidth}{!}{\input{generated/tables/statistics}}
\end{table}

\begin{figure}[t]
\centering
\input{figures/tikz/fig_anytime}
\caption{Certified width over elapsed time for the largest workload (\RepresentativeWorkload). Curves are valid at every interruption.}
\label{fig:anytime}
\end{figure}
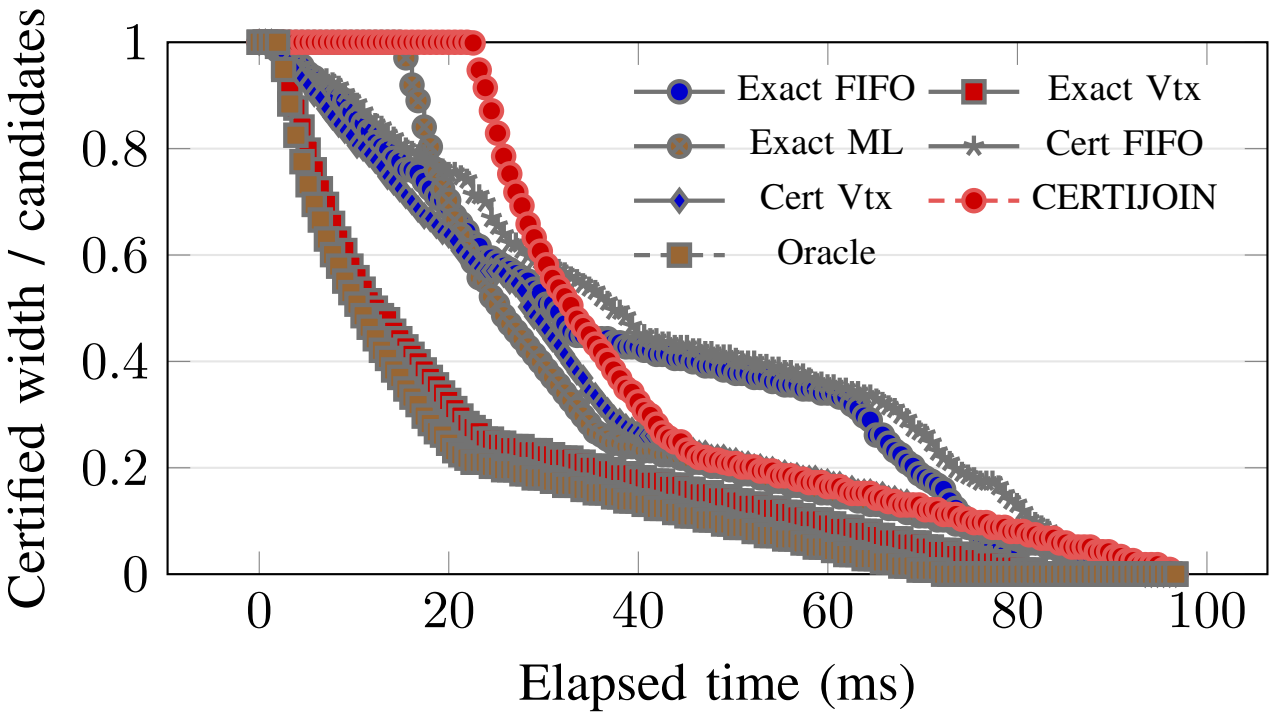

Figure~\ref{fig:anytime} shows the largest candidate workload. Every trajectory ends at zero width, but policy paths differ. Exact Vtx efficiently removes inexpensive uncertainty; the certificate oracle demonstrates that well-chosen negative certificates could improve the early curve. The implementable learner does not identify enough such actions cheaply.

\subsection{Sensitivity and held-out transfer}

\begin{figure*}[t]
\centering
\subfloat[Displacement sensitivity.]{\begin{minipage}{0.48\textwidth}\centering\input{figures/tikz/fig_translation}\end{minipage}}
\hfill
\subfloat[Leave-one-county-out behavior.]{\begin{minipage}{0.48\textwidth}\centering\input{figures/tikz/fig_county}\end{minipage}}
\caption{Primary-metric sensitivity. Each point aggregates all relevant seeds/counties or displacement regimes.}
\label{fig:sensitivity}
\end{figure*}
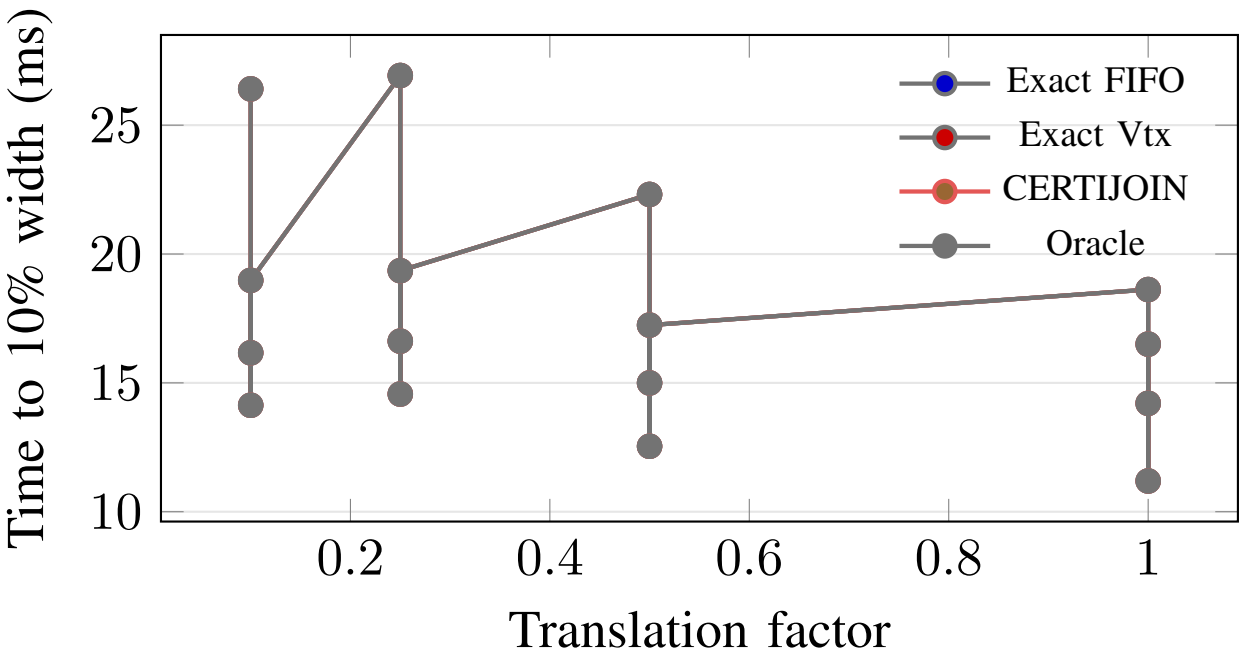
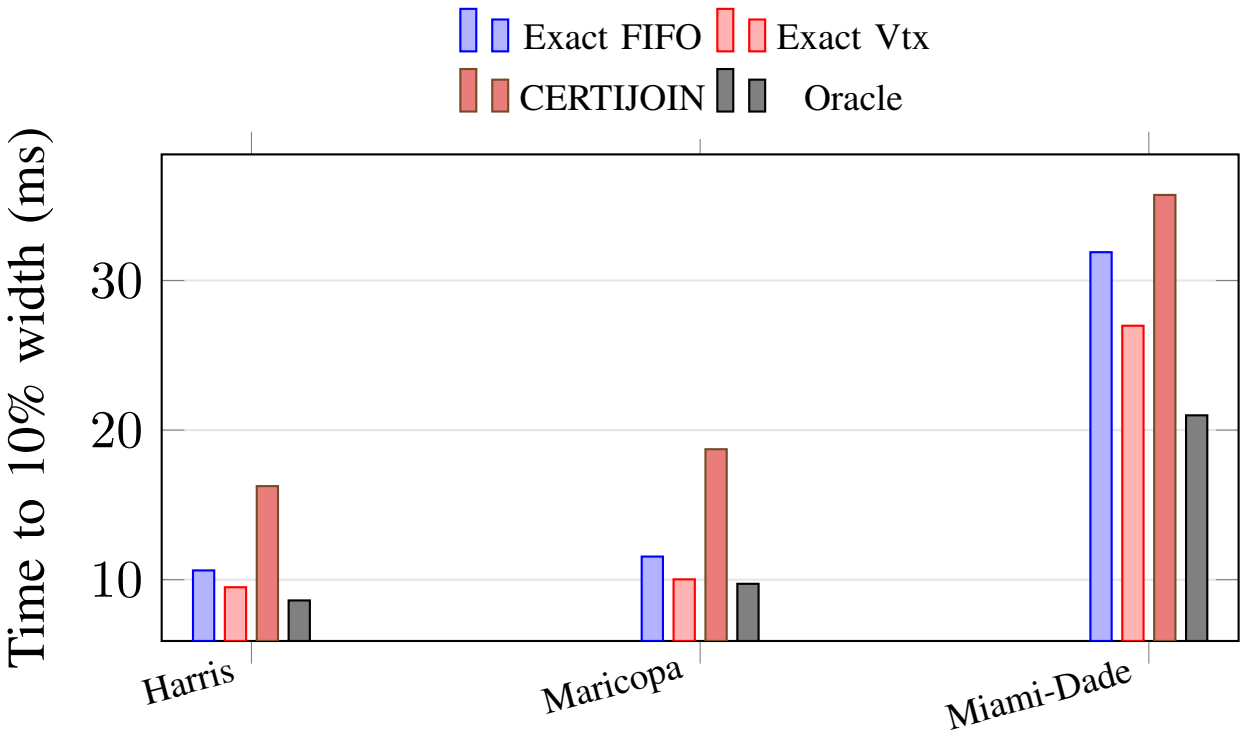

Figure~\ref{fig:sensitivity} separates displacement and county. Greater translation generally reduces candidate overlap and changes the number of expensive positive refinements. The relative ordering is stable enough that no displacement regime rescues CERTIJOIN. Held-out-county results vary in magnitude, reflecting morphology and candidate count, but Exact Vtx remains a robust benchmark. This is evidence against assuming that a learned spatial cost model transfers merely because its input features are nominally dataset independent.

\subsection{Where the overhead comes from}

\begin{figure*}[t]
\centering
\subfloat[Certificate resolution.]{\begin{minipage}{0.30\textwidth}\centering\input{figures/tikz/fig_resolution}\end{minipage}}
\hfill
\subfloat[Action cost.]{\begin{minipage}{0.30\textwidth}\centering\input{figures/tikz/fig_action_cost}\end{minipage}}
\hfill
\subfloat[Exact cost versus complexity.]{\begin{minipage}{0.31\textwidth}\centering\input{figures/tikz/fig_complexity}\end{minipage}}
\caption{Mechanism diagnostics. Conservative filters must resolve enough pairs to repay their cost, while a cheap exact-order proxy already exploits vertex-count heterogeneity.}
\label{fig:mechanism}
\end{figure*}
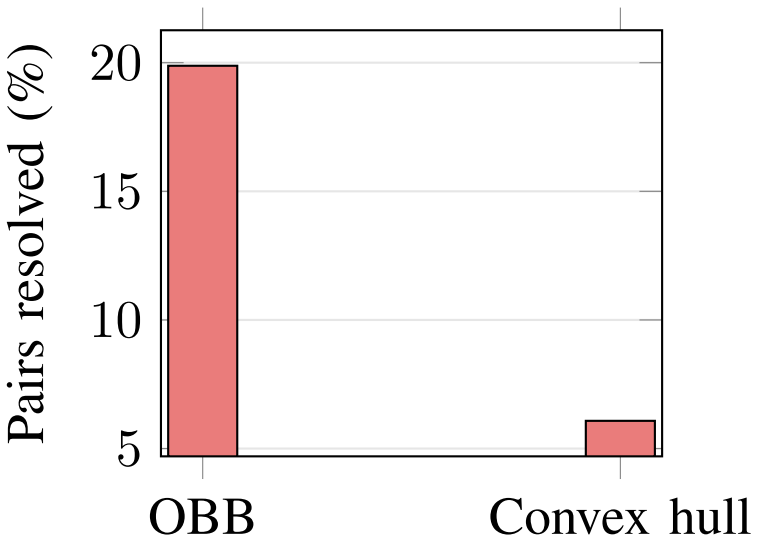
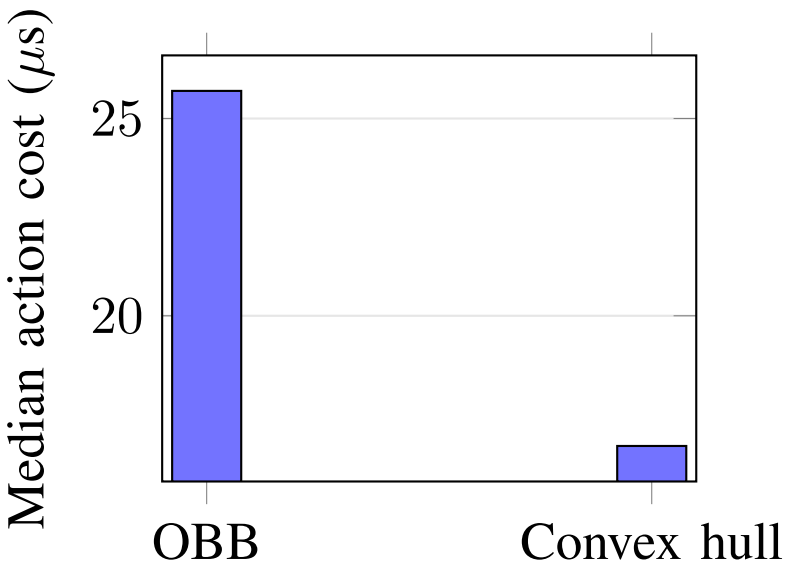
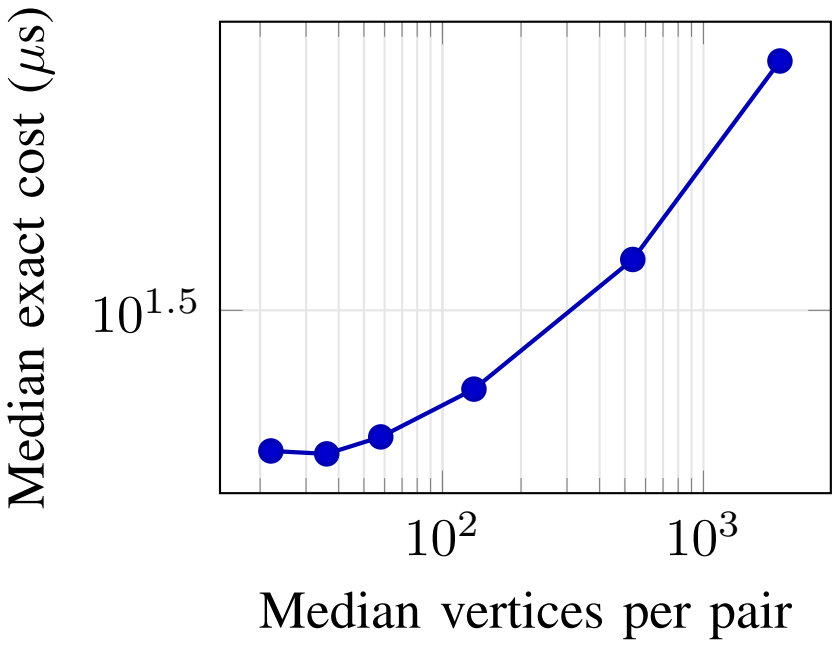

Figure~\ref{fig:mechanism} decomposes the mechanism. The OBB certificate resolves only a minority of candidate pairs; the hull resolves a still smaller conditional share. Exact cost rises sharply in the high-complexity bins, explaining why Exact Vtx is a strong anytime strategy: it consumes many low-cost pair decisions first. CERTIJOIN averages only 1.06 actions per candidate because it usually skips certificates, yet model feature construction, scoring, and heap initialization are large relative to the tens-of-microseconds predicates in these small workloads.

The engineering history strengthens this conclusion. A histogram-gradient-boosting pilot was dominated by inference. Buffered simplifications sometimes increased boundary complexity and cost more than exact disjoint tests. A pooled linear model mixed stage semantics and retained substantial generic-pipeline overhead. All three failures are preserved. The frozen stage-specific model reduces unnecessary certificate actions, but its cross-county exact-cost ordering remains worse than vertex count.

\subsection{RQ3: related-query cache reuse}

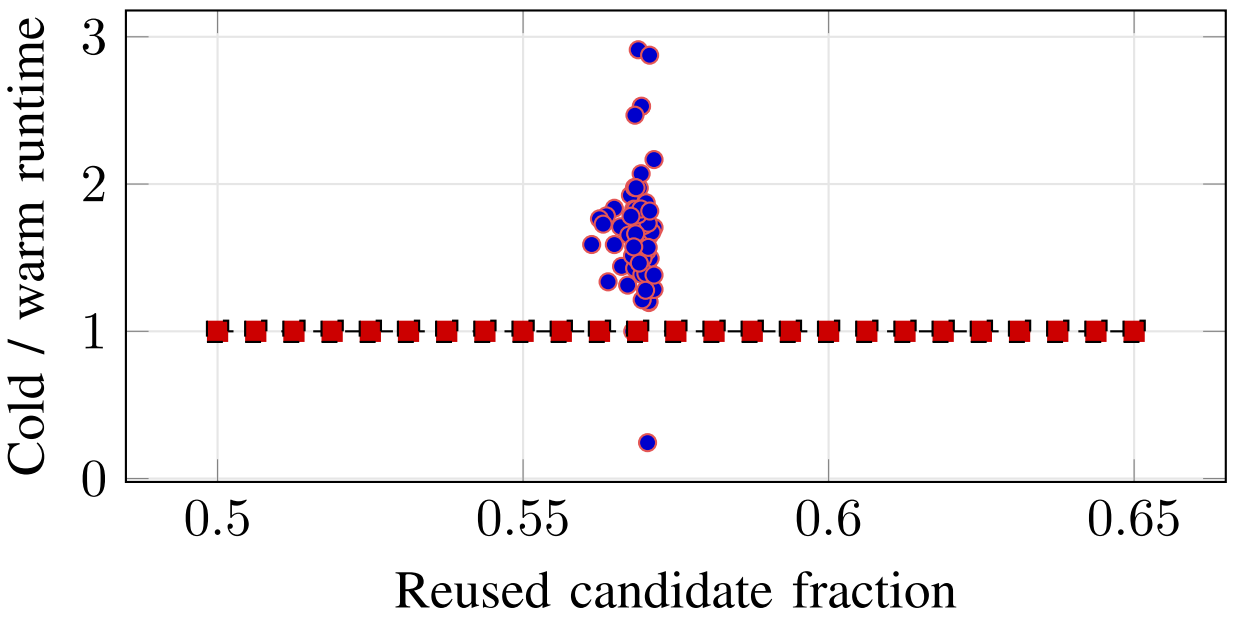
\begin{figure}[t]
\centering
\input{figures/tikz/fig_cache}
\caption{Cold-to-warm second-query speedup versus the exact-result hit fraction. The dashed line denotes parity.}
\label{fig:cache}
\end{figure}

For each workload, we form two query candidate lists containing 70\% of the original pairs with an overlapping middle segment. Query one populates exact pair results. Query two is then replayed cold and warm. Mean hit fraction is \CacheHitFraction{}, and mean $S_{\mathrm{cache}}$ is \CacheSpeedup{} with 95\% bootstrap interval \CacheSpeedupCI{}. Figure~\ref{fig:cache} shows that all evaluated warm runs lie above or near parity and that speedup grows with useful reuse, subject to fixed scheduler overhead.

RQ3 is supported for immutable objects and identical predicate semantics. It is not evidence that caching arbitrary pan/zoom queries is always safe: production keys must include object versions, CRS, predicate, and tolerance as in Eq.~\eqref{eq:cachekey}.

%% file: generated/tables/main_results.tex
\begin{tabular}{lrrrr}
\toprule
Policy & $T_{10}$ ms & AUC & Exact ms & Acts./pair \\
\midrule
Exact FIFO & 18.02 & 0.517 & 19.72 & 1.00 \\
Exact Vtx & 15.50 & 0.406 & 20.03 & 1.00 \\
Exact ML & 23.51 & 0.598 & 28.09 & 1.00 \\
Cert FIFO & 30.63 & 0.509 & 33.92 & 2.54 \\
Cert Vtx & 29.39 & 0.468 & 34.71 & 2.54 \\
CERTIJOIN & 23.57 & 0.600 & 28.05 & 1.06 \\
Oracle & 13.11 & 0.377 & 18.60 & 1.00 \\
\bottomrule
\end{tabular}

%% file: figures/tikz/fig_time10.tex
\begin{tikzpicture}
\begin{axis}[
  width=\columnwidth,height=4.7cm,
  ybar,bar width=5.5pt,ylabel={Time to 10\% width (ms)},
  xtick={0,1,2,3,4,5,6},
  xticklabels={{Exact FIFO},{Exact Vtx},{Exact ML},{Cert FIFO},{Cert Vtx},{CERTIJOIN},{Oracle}},
  x tick label style={rotate=30,anchor=east,font=\scriptsize},
  ymajorgrids,grid style={gray!20},
  enlarge x limits=0.08,
]
\addplot+[draw=black,fill=certred!78,error bars/.cd,y dir=both,y explicit]
  table[x=x,y=mean,y error plus expr=\thisrow{high}-\thisrow{mean},y error minus expr=\thisrow{mean}-\thisrow{low},col sep=comma]
  {figures/data/fig_time10.csv};
\end{axis}
\end{tikzpicture}

%% file: figures/tikz/fig_auc.tex
\begin{tikzpicture}
\begin{axis}[
  width=\columnwidth,height=4.7cm,
  ybar,bar width=5.5pt,ylabel={Normalized bound AUC},
  xtick={0,1,2,3,4,5,6},
  xticklabels={{Exact FIFO},{Exact Vtx},{Exact ML},{Cert FIFO},{Cert Vtx},{CERTIJOIN},{Oracle}},
  x tick label style={rotate=30,anchor=east,font=\scriptsize},
  ymajorgrids,grid style={gray!20},
  enlarge x limits=0.08,
]
\addplot+[draw=black,fill=certred!78,error bars/.cd,y dir=both,y explicit]
  table[x=x,y=mean,y error plus expr=\thisrow{high}-\thisrow{mean},y error minus expr=\thisrow{mean}-\thisrow{low},col sep=comma]
  {figures/data/fig_auc.csv};
\end{axis}
\end{tikzpicture}

%% file: figures/tikz/fig_total.tex
\begin{tikzpicture}
\begin{axis}[
  width=\columnwidth,height=4.7cm,
  ybar,bar width=5.5pt,ylabel={Exact completion (ms)},
  xtick={0,1,2,3,4,5,6},
  xticklabels={{Exact FIFO},{Exact Vtx},{Exact ML},{Cert FIFO},{Cert Vtx},{CERTIJOIN},{Oracle}},
  x tick label style={rotate=30,anchor=east,font=\scriptsize},
  ymajorgrids,grid style={gray!20},
  enlarge x limits=0.08,
]
\addplot+[draw=black,fill=certred!78,error bars/.cd,y dir=both,y explicit]
  table[x=x,y=mean,y error plus expr=\thisrow{high}-\thisrow{mean},y error minus expr=\thisrow{mean}-\thisrow{low},col sep=comma]
  {figures/data/fig_total.csv};
\end{axis}
\end{tikzpicture}

%% file: generated/tables/statistics.tex
\begin{tabular}{lrrr}
\toprule
Baseline & Mean diff. ms & 95\% CI & $r_{rb}$ \\
\midrule
Exact FIFO & 5.55 & [4.22, 6.81] & 0.86 \\
Exact Vtx & 8.07 & [7.12, 9.02] & 1.00 \\
Exact ML & 0.06 & [-0.95, 1.03] & 0.10 \\
Cert FIFO & -7.06 & [-8.38, -5.78] & -0.96 \\
Cert Vtx & -5.82 & [-7.12, -4.56] & -0.91 \\
\bottomrule
\end{tabular}

%% file: figures/tikz/fig_anytime.tex
\begin{tikzpicture}
\begin{axis}[width=\columnwidth,height=5.1cm,xlabel={Elapsed time (ms)},ylabel={Certified width / candidates},ymin=0,ymax=1,legend style={font=\scriptsize,at={(0.98,0.98)},anchor=north east,draw=none,fill=none},legend columns=2,ymajorgrids,grid style={gray!20}]
\addplot+[const plot,thick,color={black!55}] table[x=elapsed_ms,y=exactfifo,col sep=comma] {figures/data/fig_anytime.csv};
\addlegendentry{Exact FIFO}
\addplot+[const plot,thick,color={black!55}] table[x=elapsed_ms,y=exactcomplexity,col sep=comma] {figures/data/fig_anytime.csv};
\addlegendentry{Exact Vtx}
\addplot+[const plot,thick,color={black!55}] table[x=elapsed_ms,y=exactlearned,col sep=comma] {figures/data/fig_anytime.csv};
\addlegendentry{Exact ML}
\addplot+[const plot,thick,color={black!55}] table[x=elapsed_ms,y=certfifo,col sep=comma] {figures/data/fig_anytime.csv};
\addlegendentry{Cert FIFO}
\addplot+[const plot,thick,color={black!55}] table[x=elapsed_ms,y=certcomplexity,col sep=comma] {figures/data/fig_anytime.csv};
\addlegendentry{Cert Vtx}
\addplot+[const plot,thick,color={certred}] table[x=elapsed_ms,y=certlearned,col sep=comma] {figures/data/fig_anytime.csv};
\addlegendentry{CERTIJOIN}
\addplot+[const plot,thick,color={black!55}] table[x=elapsed_ms,y=certoracle,col sep=comma] {figures/data/fig_anytime.csv};
\addlegendentry{Oracle}
\end{axis}
\end{tikzpicture}

%% file: figures/tikz/fig_translation.tex
\begin{tikzpicture}
\begin{axis}[width=\columnwidth,height=4.8cm,xlabel={Translation factor},ylabel={Time to 10\% width (ms)},legend style={font=\scriptsize,draw=none,fill=none},ymajorgrids,grid style={gray!20}]
\addplot+[thick,mark=*,color={black!55}] table[x=factor,y=mean,col sep=comma,row predicate/.code={\edef\temp{\thisrow{policy}}\edef\target{exact_fifo}\ifx\temp\target\else\pgfplotstableuserowfalse\fi}] {figures/data/fig_translation.csv};
\addlegendentry{Exact FIFO}
\addplot+[thick,mark=*,color={black!55}] table[x=factor,y=mean,col sep=comma,row predicate/.code={\edef\temp{\thisrow{policy}}\edef\target{exact_complexity}\ifx\temp\target\else\pgfplotstableuserowfalse\fi}] {figures/data/fig_translation.csv};
\addlegendentry{Exact Vtx}
\addplot+[thick,mark=*,color={certred}] table[x=factor,y=mean,col sep=comma,row predicate/.code={\edef\temp{\thisrow{policy}}\edef\target{cert_learned}\ifx\temp\target\else\pgfplotstableuserowfalse\fi}] {figures/data/fig_translation.csv};
\addlegendentry{CERTIJOIN}
\addplot+[thick,mark=*,color={black!55}] table[x=factor,y=mean,col sep=comma,row predicate/.code={\edef\temp{\thisrow{policy}}\edef\target{cert_oracle}\ifx\temp\target\else\pgfplotstableuserowfalse\fi}] {figures/data/fig_translation.csv};
\addlegendentry{Oracle}
\end{axis}
\end{tikzpicture}

%% file: figures/tikz/fig_county.tex
\begin{tikzpicture}
\begin{axis}[width=\columnwidth,height=4.8cm,ybar,bar width=4pt,ylabel={Time to 10\% width (ms)},xtick=data,xticklabels={Harris,Maricopa,Miami-Dade},x tick label style={font=\scriptsize,rotate=15,anchor=east},legend style={font=\scriptsize,draw=none,at={(0.5,1.03)},anchor=south,legend columns=2},ymajorgrids,grid style={gray!20}]
\addplot table[x=x,y=exact_fifo,col sep=comma]{figures/data/fig_county_wide.csv};\addlegendentry{Exact FIFO}
\addplot table[x=x,y=exact_complexity,col sep=comma]{figures/data/fig_county_wide.csv};\addlegendentry{Exact Vtx}
\addplot+[fill=certred!78] table[x=x,y=cert_learned,col sep=comma]{figures/data/fig_county_wide.csv};\addlegendentry{CERTIJOIN}
\addplot table[x=x,y=cert_oracle,col sep=comma]{figures/data/fig_county_wide.csv};\addlegendentry{Oracle}
\end{axis}
\end{tikzpicture}

%% file: figures/tikz/fig_resolution.tex
\begin{tikzpicture}
\begin{axis}[width=0.90\columnwidth,height=4.4cm,ybar,bar width=13pt,ylabel={Pairs resolved (\%)},xtick={0,1},xticklabels={{OBB},{Convex hull}},ymajorgrids,grid style={gray!20}]
\addplot+[fill=certred!78,draw=black] table[x=stage,y expr=100*\thisrow{resolution_rate},col sep=comma]{figures/data/fig_certificate.csv};
\end{axis}
\end{tikzpicture}

%% file: figures/tikz/fig_action_cost.tex
\begin{tikzpicture}
\begin{axis}[width=0.94\columnwidth,height=4.4cm,ybar,bar width=13pt,ylabel={Median action cost ($\mu$s)},xtick={0,1},xticklabels={{OBB},{Convex hull}},ymajorgrids,grid style={gray!20}]
\addplot+[fill=blue!55,draw=black] table[x=stage,y=median_us,col sep=comma]{figures/data/fig_certificate.csv};
\end{axis}
\end{tikzpicture}

%% file: figures/tikz/fig_complexity.tex
\begin{tikzpicture}
\begin{axis}[width=\columnwidth,height=4.7cm,xmode=log,ymode=log,xlabel={Median vertices per pair},ylabel={Median exact cost ($\mu$s)},grid=both,grid style={gray!20}]
\addplot+[thick,mark=*,color=blue!70!black] table[x=vertices_median,y=exact_us_median,col sep=comma]{figures/data/fig_complexity.csv};
\end{axis}
\end{tikzpicture}

%% file: figures/tikz/fig_cache.tex
\begin{tikzpicture}
\begin{axis}[width=\columnwidth,height=4.7cm,xlabel={Reused candidate fraction},ylabel={Cold / warm runtime},ymajorgrids,xmajorgrids,grid style={gray!20}]
\addplot+[only marks,mark=*,mark size=1.6pt,color=certred] table[x=hit_fraction,y=speedup,col sep=comma]{figures/data/fig_cache.csv};
\addplot+[black,dashed,domain=0.5:0.65] {1};
\end{axis}
\end{tikzpicture}

%% file: sections/discussion.tex
\section{Discussion}

\subsection{Break-even condition}

Suppose a certificate costs $c_c$, resolves a pair with probability $p$, and otherwise leaves an exact action of cost $c_e$. Its expected work is $c_c+(1-p)c_e$, compared with $c_e$ for direct exact refinement. The elementary break-even condition is
\begin{equation}
p\,c_e>c_c. \label{eq:breakeven}
\end{equation}
This condition is necessary at pair level but not sufficient for a useful anytime system. Online scoring cost $c_s$, priority-queue overhead $c_h$, preprocessing amortization, and the desired tolerance also matter. For $m$ considered pairs, a coarse requirement becomes
\begin{equation}
\sum_{q=1}^{m}(p_qc_{e,q}-c_{c,q}) > c_s+c_h. \label{eq:globalbreak}
\end{equation}
The oracle result implies positive terms exist. The implemented learner fails because the realized subset and savings do not cover scoring overhead, while vertex count provides a nearly free exact-cost proxy.

\subsection{Implications for system design}

First, every proposed learned certificate scheduler should be compared with exact work ordered by a transparent complexity feature, not only FIFO. Second, per-pair inference must be measured when predicates are cheap; model accuracy without decision overhead is insufficient. Third, filters should be evaluated by resolution probability conditioned on their actual position in a ladder. Fourth, cache reuse can dominate within-query cleverness in interactive sessions. The latter suggests moving investment from ever richer online models toward safe versioned reuse, background preprocessing, and batched vectorized predicates.

The aggregate interval is still useful even when it is not faster. It offers a contract unavailable from a bare progressive prefix. A UI can display ``between $L$ and $U$ matches,'' choose whether the interval is actionable, or continue to exact completion. In regulated or safety-relevant workflows, deterministic conservatism may justify modest overhead. That value proposition is different from claiming lower latency.

\subsection{Relationship to closest recent work}

SJML demonstrates portable learned decisions at dataset/plan level and notes that complex refinement deserves further attention \cite{vu2024sjml}. Raster Intervals provide materially stronger pair filters than our OBB/hull ladder \cite{georgiadis2023intervals,georgiadis2025raster}. The Decode-Work Law provides progressive exactness over compressed geometry \cite{mandarapu2026decode}. A compelling next system would combine those representations with this bound ledger and a scheduler optimized for measured end-to-end marginal value. Until implemented, that combination is a research direction, not a contribution of the present prototype.

\subsection{Threats to validity}

\textbf{Internal validity.} Microsecond timings on a two-core laptop are noisy. Pair traces are collected once and replayed, so policies see identical action costs, improving paired comparability but omitting cache and branch effects that an online interleaving might induce. Python overhead is real for this prototype yet need not match a compiled engine. Post-pilot amendments were disclosed and the final specification was frozen before the reported run; the study is not preregistered.

\textbf{Construct validity.} Width normalized by candidate count treats every unresolved pair equally and studies count queries, not materialization order or spatial distribution of returned features. Normalized AUC can hide absolute overhead, so we report it beside millisecond tolerances and exact completion. The synthetic translation regime preserves object morphology and may not mimic arbitrary layer pairs.

\textbf{External validity.} Three U.S. water datasets, 420 sampled polygons per fold, one exact library, and one machine do not establish database-scale performance. No direct PostGIS, Sedona, raster-interval, or compressed-geometry execution is included. The cache experiment assumes stable identifiers and immutable geometry. Results may change with prepared geometries, SIMD/GPU execution, geographic reprojection, different predicates, or high-latency storage.

\textbf{Conclusion validity.} Sixty paired workloads and five seeds support uncertainty estimates for this design, not universal rankings. Bootstrap intervals summarize the sampled workload population. Multiple-comparison correction reduces false discoveries, but county-level dependence remains. The appropriate conclusion is that the evaluated learner fails its positive go/no-go test while cache reuse succeeds under the stated overlap, not that certified scheduling can never help.

\subsection{Reproducibility and responsible submission}

The package exposes source URLs and hashes, pinned environments, action traces, all plot CSVs, normal Python figures, TikZ paper figures, statistical tests, a claim--evidence matrix, and failed pilots. A validator fails if any interval excludes the oracle or if final bounds differ. The paper also discloses AI assistance. Before submission, named human authors must rerun the artifact, inspect all automatically generated text and references, and decide whether a negative/design-space contribution matches the venue. The package explicitly marks a positive TKDE speedup claim as no-go pending engine-scale and recent-baseline integration.

%% file: sections/artifact.tex
\section{Artifact and Audit Protocol}

\subsection{Reproduction graph}

The release is organized as a dependency graph rather than a collection of hand-edited outputs. First, the download script retrieves three official Census archives and records their URL, length, and SHA-256 digest. Second, the experiment script constructs seeded workloads, measures pair actions, trains only on non-held-out counties, replays all policies, and writes raw and processed CSV files. Third, the bibliography script resolves 25 DOI records through Crossref and appends five primary-source records whose definitive metadata are hosted by arXiv or OpenProceedings. Fourth, the artifact generator recomputes statistical tests, table fragments, macro values, plot data, 10 Python plots in PNG and vector PDF, and 11 TikZ panels. Fifth, the validator checks results and manuscript constraints. Finally, Tectonic compiles the same sources intended for Overleaf.

The validator fails closed on six scientific conditions: every row must satisfy Eq.~\eqref{eq:invariant}; $L_t$ may not decrease; $U_t$ may not increase; every final row must be exact; the environment must report zero certificate violations; and the expected workload, policy, seed, reference, and figure counts must be present. It additionally verifies that the abstract and conclusion contain exactly 200 words. The checked report covers 58,795 emitted states.

\subsection{Pilot preservation}

The audit trail contains four non-confirmatory stages. The first used histogram-gradient-boosting predictors and showed that generic inference could dominate GEOS predicates. The second used buffered topology-preserving simplifications; profiling showed that buffering sometimes created costly boundaries, so transparent OBB/hull supersets replaced them. The third full-scale run exposed the stratification-order defect that favored FIFO. The fourth used a pooled linear model whose scoring overhead and shared stage relationship erased the oracle opportunity. Each affected metric, curve, trace, or statistical file is stored under an explicitly named failed-pilot directory. None contributes a value to the definitive manuscript tables.

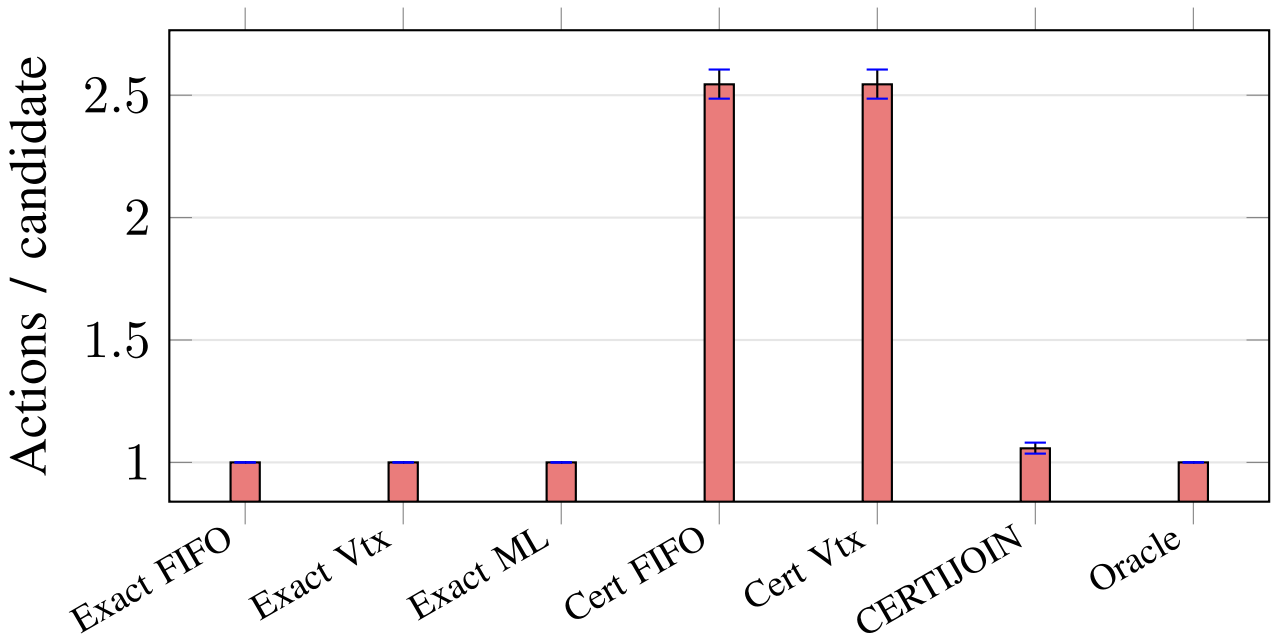
\begin{figure}[t]
\centering
\input{figures/tikz/fig_actions}
\caption{Mean actions per candidate with 95\% bootstrap intervals. Forced ladders pay more than two actions per pair; selective policies usually jump to exact.}
\label{fig:actions}
\end{figure}

This preservation matters because Fig.~\ref{fig:actions} alone can make the final selective design look inevitable. It was not. The progression was informed by observed failures and is documented as engineering iteration, not preregistration. The frozen final run began only after the stage-specific model, seeded enumeration, policy set, and primary tolerance were fixed.

\subsection{Claim--evidence discipline}

Every quantitative sentence maps to a generated file in the claim--evidence matrix. Soundness maps to processed curves and the environment record. Single-query comparisons map to per-workload metrics and paired statistics. Cache claims map to cold/warm session rows. Literature recency maps to the 30-record verification ledger. Figure captions avoid significance language unless the relevant paired interval and Holm-adjusted test support it.

The release distinguishes three levels of evidence. A \emph{proved invariant} follows from conservative set containment and permitted state transitions. An \emph{observed result} is limited to the recorded data, seeds, machine, and implementation. A \emph{design hypothesis}, such as closing the oracle gap with raster intervals, is stated only as future work. In particular, zero observed violations supports implementation checking but is not substituted for the set proof; an oracle speedup identifies opportunity but is not attributed to CERTIJOIN.

\subsection{Submission gate}

The project supplies an IEEE-formatted, compilable manuscript, not a guarantee of Q1 acceptance. Its audit assigns separate statuses to topical fit, artifact completeness, and scientific claim strength. TKDE fits query processing, algorithms, and performance evaluation, and an accessible 2025 SCImago-derived record lists it as Q1. The current positive single-query gate nevertheless fails. Before asserting a state-of-the-art spatial-join system, authors must integrate a production engine, execute the public raster/compressed baselines under comparable accounting, and show improvement over Exact Vtx across broader full-scale data. Without that extension, the defensible submission is the present negative/design-space study. This gate prevents packaging quality from being mistaken for empirical novelty.

%% file: figures/tikz/fig_actions.tex
\begin{tikzpicture}
\begin{axis}[
  width=\columnwidth,height=4.7cm,
  ybar,bar width=5.5pt,ylabel={Actions / candidate},
  xtick={0,1,2,3,4,5,6},
  xticklabels={{Exact FIFO},{Exact Vtx},{Exact ML},{Cert FIFO},{Cert Vtx},{CERTIJOIN},{Oracle}},
  x tick label style={rotate=30,anchor=east,font=\scriptsize},
  ymajorgrids,grid style={gray!20},
  enlarge x limits=0.08,
]
\addplot+[draw=black,fill=certred!78,error bars/.cd,y dir=both,y explicit]
  table[x=x,y=mean,y error plus expr=\thisrow{high}-\thisrow{mean},y error minus expr=\thisrow{mean}-\thisrow{low},col sep=comma]
  {figures/data/fig_actions.csv};
\end{axis}
\end{tikzpicture}

%% file: sections/conclusion.tex
\section{Conclusion}

CERTIJOIN asked whether ordering of geometry certificates could make an exact polygon join useful at interruption times. The correctness answer is yes: a lower bound from exact positives and an upper bound counting unresolved candidates encloses the final result, independent of scheduler error. The performance answer is no. Across 60 leave-one-county-out workloads and 24,109 candidate pairs, the learned certificate policy needed 23.57 milliseconds to reach 10 percent relative width, while vertex-count-ordered exact refinement needed 15.50 milliseconds. Forced certificate ladders were slower. An oracle reached 13.11 milliseconds, proving that useful actions exist but not that the model can select them economically. The positive result is reuse: exact decisions shared by candidate sets produced a 1.68-fold warm-query speedup with zero certificate violations. This shifts the design target. Future work should combine stronger raster or compressed-geometry certificates with compiled batch scoring, versioned cache keys, production PostGIS or Sedona integration, and full-scale workload diversity. Until such a system closes the oracle gap against transparent exact ordering, deterministic interruption bounds should be justified as an interface and auditability feature, not advertised as a general latency improvement. The released artifact makes that boundary directly testable rather than rhetorical for future systems.

%% file: references.bib
@article{vu2024sjml,
  author = {Tin Vu and Alberto Belussi and Sara Migliorini and Ahmed Eldawy},
  title = {{A learning-based framework for spatial join processing: estimation, optimization and tuning}},
  journal = {The VLDB Journal},
  year = {2024},
  volume = {33},
  number = {4},
  pages = {1155--1177},
  doi = {10.1007/s00778-024-00836-1},
  url = {https://doi.org/10.1007/s00778-024-00836-1}
}

@article{georgiadis2025raster,
  author = {Thanasis Georgiadis and Eleni Tzirita Zacharatou and Nikos Mamoulis},
  title = {{Raster interval object approximations for spatial intersection joins}},
  journal = {The VLDB Journal},
  year = {2025},
  volume = {34},
  number = {1},
  doi = {10.1007/s00778-024-00887-4},
  url = {https://doi.org/10.1007/s00778-024-00887-4}
}

@inproceedings{bast2025joins,
  author = {Hannah Bast and Patrick Brosi and Johannes Kalmbach},
  title = {{Efficient Spatial Joins on Large Geometry Sets}},
  booktitle = {Proceedings of the 33rd ACM International Conference on Advances in Geographic Information Systems},
  year = {2025},
  pages = {466--476},
  doi = {10.1145/3748636.3762757},
  url = {https://doi.org/10.1145/3748636.3762757}
}

@inproceedings{vu2021optimizer,
  author = {Tin Vu and Alberto Belussi and Sara Migliorini and Ahmed Eldawy},
  title = {{A Learned Query Optimizer for Spatial Join}},
  booktitle = {Proceedings of the 29th International Conference on Advances in Geographic Information Systems},
  year = {2021},
  pages = {458--467},
  doi = {10.1145/3474717.3484217},
  url = {https://doi.org/10.1145/3474717.3484217}
}

@article{papadakis2022progressive,
  author = {George Papadakis and George Mandilaras and Nikos Mamoulis and Manolis Koubarakis},
  title = {{Static and Dynamic Progressive Geospatial Interlinking}},
  journal = {ACM Transactions on Spatial Algorithms and Systems},
  year = {2022},
  volume = {8},
  number = {2},
  pages = {1--41},
  doi = {10.1145/3510025},
  url = {https://doi.org/10.1145/3510025}
}

@article{zhang2024learning,
  author = {Xin Zhang and Ahmed Eldawy},
  title = {{Spatial Query Optimization With Learning}},
  journal = {Proceedings of the VLDB Endowment},
  year = {2024},
  volume = {17},
  number = {12},
  pages = {4245--4248},
  doi = {10.14778/3685800.3685846},
  url = {https://doi.org/10.14778/3685800.3685846}
}

@article{migliorini2024embeddings,
  author = {Alberto Belussi and Sara Migliorini and Ahmed Eldawy},
  title = {{A Generic Machine Learning Model for Spatial Query Optimization based on Spatial Embeddings}},
  journal = {ACM Transactions on Spatial Algorithms and Systems},
  year = {2024},
  volume = {10},
  number = {4},
  pages = {1--33},
  doi = {10.1145/3657633},
  url = {https://doi.org/10.1145/3657633}
}

@article{polycard2025,
  author = {Yuchen Ji and Daichi Amagata and Yuya Sasaki and Takahiro Hara},
  title = {{PolyCard: A learned cardinality estimator for intersection queries on spatial polygons}},
  journal = {Journal of Intelligent Information Systems},
  year = {2025},
  volume = {63},
  number = {3},
  pages = {873--891},
  doi = {10.1007/s10844-025-00921-z},
  url = {https://doi.org/10.1007/s10844-025-00921-z}
}

@article{braghetto2024distance,
  author = {Guillermo de Bernardo and Miguel R. Penabad and Antonio Corral and Nieves R. Brisaboa},
  title = {{Classic distance join queries using compact data structures}},
  journal = {Information Sciences},
  year = {2024},
  volume = {674},
  pages = {120732},
  doi = {10.1016/j.ins.2024.120732},
  url = {https://doi.org/10.1016/j.ins.2024.120732}
}

@article{georgiadis2023intervals,
  author = {Thanasis Georgiadis and Nikos Mamoulis},
  title = {{Raster Intervals: An Approximation Technique for Polygon Intersection Joins}},
  journal = {Proceedings of the ACM on Management of Data},
  year = {2023},
  volume = {1},
  number = {1},
  pages = {1--18},
  doi = {10.1145/3588716},
  url = {https://doi.org/10.1145/3588716}
}

@inproceedings{eldawy2021beast,
  author = {Ahmed Eldawy and Vagelis Hristidis and Saheli Ghosh and Majid Saeedan and Akil Sevim and A.B. Siddique and Samriddhi Singla and Ganesh Sivaram and Tin Vu and Yaming Zhang},
  title = {{Beast}},
  booktitle = {Proceedings of the 30th ACM International Conference on Information \& Knowledge Management},
  year = {2021},
  pages = {3796--3807},
  doi = {10.1145/3459637.3481897},
  url = {https://doi.org/10.1145/3459637.3481897}
}

@article{stutbrin2026,
  author = {Peng Tang and Lijun Wang and Linshu Hu and Yusen Hu and Yuhang Meng and Feng Zhang and Renyi Liu},
  title = {{STUBRIN: A Spatio-Temporal Prediction Enhanced Learned Index for Spatial Data}},
  journal = {IEEE Transactions on Knowledge and Data Engineering},
  year = {2026},
  volume = {38},
  number = {7},
  pages = {4742--4755},
  doi = {10.1109/tkde.2026.3682010},
  url = {https://doi.org/10.1109/tkde.2026.3682010}
}

@article{slbrin2023,
  author = {Lijun Wang and Linshu Hu and Chenhua Fu and Yuhan Yu and Peng Tang and Feng Zhang and Renyi Liu},
  title = {{SLBRIN: A Spatial Learned Index Based on BRIN}},
  journal = {ISPRS International Journal of Geo-Information},
  year = {2023},
  volume = {12},
  number = {4},
  pages = {171},
  doi = {10.3390/ijgi12040171},
  url = {https://doi.org/10.3390/ijgi12040171}
}

@inproceedings{qi2020lisa,
  author = {Pengfei Li and Hua Lu and Qian Zheng and Long Yang and Gang Pan},
  title = {{LISA: A Learned Index Structure for Spatial Data}},
  booktitle = {Proceedings of the 2020 ACM SIGMOD International Conference on Management of Data},
  year = {2020},
  pages = {2119--2133},
  doi = {10.1145/3318464.3389703},
  url = {https://doi.org/10.1145/3318464.3389703}
}

@article{brinkhoff1994multistep,
  author = {Thomas Brinkhoff and Hans-Peter Kriegel and Ralf Schneider and Bernhard Seeger},
  title = {{Multi-step processing of spatial joins}},
  journal = {ACM SIGMOD Record},
  year = {1994},
  volume = {23},
  number = {2},
  pages = {197--208},
  doi = {10.1145/191843.191880},
  url = {https://doi.org/10.1145/191843.191880}
}

@article{jacox2007techniques,
  author = {Edwin H. Jacox and Hanan Samet},
  title = {{Spatial join techniques}},
  journal = {ACM Transactions on Database Systems},
  year = {2007},
  volume = {32},
  number = {1},
  pages = {7},
  doi = {10.1145/1206049.1206056},
  url = {https://doi.org/10.1145/1206049.1206056}
}

@article{aji2013hadoopgis,
  author = {Ablimit Aji and Fusheng Wang and Hoang Vo and Rubao Lee and Qiaoling Liu and Xiaodong Zhang and Joel Saltz},
  title = {{Hadoop GIS}},
  journal = {Proceedings of the VLDB Endowment},
  year = {2013},
  volume = {6},
  number = {11},
  pages = {1009--1020},
  doi = {10.14778/2536222.2536227},
  url = {https://doi.org/10.14778/2536222.2536227}
}

@inproceedings{eldawy2015spatialhadoop,
  author = {Ahmed Eldawy and Mohamed F. Mokbel},
  title = {{SpatialHadoop: A MapReduce framework for spatial data}},
  booktitle = {2015 IEEE 31st International Conference on Data Engineering},
  year = {2015},
  pages = {1352--1363},
  doi = {10.1109/icde.2015.7113382},
  url = {https://doi.org/10.1109/icde.2015.7113382}
}

@inproceedings{yu2015geospark,
  author = {Jia Yu and Jinxuan Wu and Mohamed Sarwat},
  title = {{GeoSpark}},
  booktitle = {Proceedings of the 23rd SIGSPATIAL International Conference on Advances in Geographic Information Systems},
  year = {2015},
  pages = {1--4},
  doi = {10.1145/2820783.2820860},
  url = {https://doi.org/10.1145/2820783.2820860}
}

@inproceedings{xie2016simba,
  author = {Dong Xie and Feifei Li and Bin Yao and Gefei Li and Liang Zhou and Minyi Guo},
  title = {{Simba}},
  booktitle = {Proceedings of the 2016 International Conference on Management of Data},
  year = {2016},
  pages = {1071--1085},
  doi = {10.1145/2882903.2915237},
  url = {https://doi.org/10.1145/2882903.2915237}
}

@article{pandey2018systems,
  author = {Varun Pandey and Andreas Kipf and Thomas Neumann and Alfons Kemper},
  title = {{How good are modern spatial analytics systems?}},
  journal = {Proceedings of the VLDB Endowment},
  year = {2018},
  volume = {11},
  number = {11},
  pages = {1661--1673},
  doi = {10.14778/3236187.3236213},
  url = {https://doi.org/10.14778/3236187.3236213}
}

@inproceedings{doraiswamy2020gpu,
  author = {Harish Doraiswamy and Juliana Freire},
  title = {{A GPU-friendly Geometric Data Model and Algebra for Spatial Queries}},
  booktitle = {Proceedings of the 2020 ACM SIGMOD International Conference on Management of Data},
  year = {2020},
  pages = {1875--1885},
  doi = {10.1145/3318464.3389774},
  url = {https://doi.org/10.1145/3318464.3389774}
}

@inproceedings{nobari2014spinoja,
  author = {Suprio Ray and Bogdan Simion and Angela Demke Brown and Ryan Johnson},
  title = {{Skew-resistant parallel in-memory spatial join}},
  booktitle = {Proceedings of the 26th International Conference on Scientific and Statistical Database Management},
  year = {2014},
  pages = {1--12},
  doi = {10.1145/2618243.2618262},
  url = {https://doi.org/10.1145/2618243.2618262}
}

@inproceedings{zhang2009sjmr,
  author = {Shubin Zhang and Jizhong Han and Zhiyong Liu and Kai Wang and Zhiyong Xu},
  title = {{SJMR: Parallelizing spatial join with MapReduce on clusters}},
  booktitle = {2009 IEEE International Conference on Cluster Computing and Workshops},
  year = {2009},
  pages = {1--8},
  doi = {10.1109/clustr.2009.5289178},
  url = {https://doi.org/10.1109/clustr.2009.5289178}
}

@article{stolper2014progressive,
  author = {Charles D. Stolper and Adam Perer and David Gotz},
  title = {{Progressive Visual Analytics: User-Driven Visual Exploration of In-Progress Analytics}},
  journal = {IEEE Transactions on Visualization and Computer Graphics},
  year = {2014},
  volume = {20},
  number = {12},
  pages = {1653--1662},
  doi = {10.1109/tvcg.2014.2346574},
  url = {https://doi.org/10.1109/tvcg.2014.2346574}
}

@misc{koutroumanis2025adaptive,
  author = {Nikolaos Koutroumanis and Christos Doulkeridis and Akrivi Vlachou},
  title = {{Parallel Spatial Join Processing with Adaptive Replication}},
  booktitle = {Proceedings of the 28th International Conference on Extending Database Technology},
  year = {2025},
  pages = {464--476},
  doi = {10.48786/edbt.2025.37},
  url = {https://www.openproceedings.org/2025/conf/edbt/paper-120.pdf}
}

@misc{doraiswamy2022spade,
  author = {Harish Doraiswamy and Juliana Freire},
  title = {{GPU-Powered Spatial Database Engine for Commodity Hardware: Extended Version}},
  booktitle = {arXiv preprint arXiv:2203.14362},
  year = {2022},
  doi = {10.48550/arXiv.2203.14362},
  url = {https://arxiv.org/abs/2203.14362}
}

@misc{mandarapu2026decode,
  author = {Madhulatha Mandarapu and Sandeep Kunkunuru},
  title = {{The Decode-Work Law: Margin-Governed, Provably-Exact Spatial Joins over Compressed Geometry}},
  booktitle = {arXiv preprint arXiv:2607.01182},
  year = {2026},
  doi = {10.48550/arXiv.2607.01182},
  url = {https://arxiv.org/abs/2607.01182}
}

@misc{liu2025solar,
  author = {Yongyi Liu and Ahmed Mahmood and Amr Magdy and Minyao Zhu},
  title = {{SOLAR: Scalable Distributed Spatial Joins through Learning-based Optimization}},
  booktitle = {arXiv preprint arXiv:2504.01292},
  year = {2025},
  doi = {10.48550/arXiv.2504.01292},
  url = {https://arxiv.org/abs/2504.01292}
}

@misc{sheng2023wisk,
  author = {Yufan Sheng and Xin Cao and Yixiang Fang and Kaiqi Zhao and Jianzhong Qi and Gao Cong and Wenjie Zhang},
  title = {{WISK: A Workload-aware Learned Index for Spatial Keyword Queries}},
  booktitle = {arXiv preprint arXiv:2302.14287},
  year = {2023},
  doi = {10.48550/arXiv.2302.14287},
  url = {https://arxiv.org/abs/2302.14287}
}

@article{a5,
  title={Web data retrieval: solving spatial range queries using k-nearest neighbor searches},
  author={Bae, Wan D and Alkobaisi, Shayma and Kim, Seon Ho and Narayanappa, Sada and Shahabi, Cyrus},
  journal={GeoInformatica},
  volume={13},
  number={4},
  pages={483--514},
  year={2009},
  publisher={Springer}
}

@article{a6,
  title={Predicting health risks of adult asthmatics susceptible to indoor air quality using improved logistic and quantile regression models},
  author={Bae, Wan D and Alkobaisi, Shayma and Horak, Matthew and Park, Choon-Sik and Kim, Sungroul and Davidson, Joel},
  journal={Life},
  volume={12},
  number={10},
  pages={1631},
  year={2022},
  publisher={MDPI}
}

@inproceedings{a8,
  title={The Tornado model: Uncertainty model for continuously changing data},
  author={Yu, Byunggu and Kim, Seon Ho and Alkobaisi, Shayma and Bae, Wan D and Bailey, Thomas},
  booktitle={International Conference on Database Systems for Advanced Applications},
  pages={624--636},
  year={2007},
  organization={Springer}
}

@article{a9,
  title={Open source computer game application: An empirical analysis of quality concerns},
  author={Ahmed, Faheem and Zia, Muhammad and Mahmood, Hasan and Al Kobaisi, Shayma},
  journal={Entertainment Computing},
  volume={21},
  pages={1--10},
  year={2017},
  publisher={Elsevier}
}

@article{a10,
  title={An interactive framework for spatial joins: a statistical approach to data analysis in GIS},
  author={Alkobaisi, Shayma and Bae, Wan D and Vojt{\v{e}}chovsk{\`y}, Petr and Narayanappa, Sada},
  journal={GeoInformatica},
  volume={16},
  number={2},
  pages={329--355},
  year={2012},
  publisher={Springer}
}

@inproceedings{a11,
  title={An interactive framework for raster data spatial joins},
  author={Bae, Wan D and Vojt{\v{e}}chovsk{\`y}, Petr and Alkobaisi, Shayma and Leutenegger, Scott T and Kim, Seon Ho},
  booktitle={Proceedings of the 15th annual ACM international symposium on Advances in geographic information systems},
  pages={1--8},
  year={2007}
}

@article{a12,
  title={Artificial intelligence algorithms in asthma management: a review of data engineering, predictive models, and future implications},
  author={Alkobaisi, Shayma and Safdar, Muhammad Farhan and Pa{\l}ka, Piotr and Abu Ali, Najah Abed},
  journal={Applied Sciences},
  volume={15},
  number={7},
  pages={3609},
  year={2025},
  publisher={MDPI}
}
